\documentclass[universe,article,submit,moreauthors]{Definitions/mdpi}
\firstpage{1}
\pubvolume{1}
\issuenum{1}
\articlenumber{0}
\pubyear{2026}
\copyrightyear{2026}
\datereceived{ }
\daterevised{ }
\dateaccepted{ }
\datepublished{ }
\renewcommand{\linenumbers}{}

\newcommand{\msun}{\,\mathrm{M}_\odot}
\newcommand{\etaV}{\eta_V}
\newcommand{\etaD}{\eta_D}
\newcommand{\Rcanonic}{R_{1.4}}
\newcommand{\tilt}{\mathcal{T}}

\Title{Physics-Informed Bayesian Analysis Provides a Microscopic Interpretation of Model-Agnostic Inference of the Neutron-Star Equation of State}

\Author{Alexander Ayriyan \textsuperscript{1,}*\orcidA{} and Oleksii Ivanytskyi \textsuperscript{2, 3}\orcidB{}}
\AuthorNames{Alexander Ayriyan and Oleksii Ivanytskyi}
\address{%
	\textsuperscript{1} \quad A. Alikhanyan National Science Laboratory, Alikhanyan Brothers street 2, 0036 Yerevan, Armenia\\
	\textsuperscript{2} \quad Institute of Theoretical Physics, University of Wroc{\l}aw, Max Born Pl. 9, 50-204 Wroc{\l}aw, Poland\\
	\textsuperscript{3} \quad Deutsches Zentrum f\"ur Astrophysik (DZA), Postplatz 1, 02826 G\"orlitz, Germany}

\corres{Correspondence: alexander.ayriyan@gmail.com}

\abstract{We compare the posterior of our recent physics-informed Bayesian analysis of hybrid neutron stars with two public model-agnostic ensembles of equations of state (EOSs) generated by Gaussian processes. The hybrid EOSs combine the relativistic density functional DD2Y-T with hyperons and the asymptotically conformal three-flavor nonlocal Nambu--Jona-Lasinio model of color-flavor-locked quark matter. The comparison is made in terms of two characteristics of the mass-radius relation, the radius $R_{1.4}$ and the tilt $\tilt = R_{1.8}-R_{1.2}$. We suggest quantifying the correspondence between the posteriors obtained with agnostic and physics-informed priors by their Bhattacharyya coefficient in the plane of the radius $R_{1.4}$ and the tilt $\tilt$. A high degree of correspondence means that the agnostic result admits a microscopic interpretation with a deconfinement phase transition in neutron-star interiors. In these coordinates ($R_{1.4}$, $\tilt$) the hybrid posterior is compatible with the considered agnostic analyses. The hybrid EOSs inside the 68\% regions of the agnostic posteriors form a narrow band in the plane of the vector and diquark couplings. This band corresponds to a deconfinement onset at $n\simeq(1.0$--$1.4)\,n_0$ in stars of $0.25$--$0.52\msun$, so that all heavier stars have quark cores, and to maximum masses of $2.02$--$2.14\msun$.}


\makeatletter
\g@addto@macro\ps@plain{\fancyfoot[R]{}}
\makeatother

\begin{document}

	\section{Introduction}
	
	Neutron stars (NSs) give access to cold strongly interacting matter at densities of several nuclear saturation densities $n_0=0.16$~fm$^{-3}$. Their masses and radii measured by radio timing and by the NICER X-ray telescope, together with the tidal deformability measured in the binary NS merger GW170817, constrain the equation of state (EOS) of this matter through the Tolman--Oppenheimer--Volkoff (TOV) equations. The observational uncertainties are still large, and the inversion from observables to the EOS is therefore performed with Bayesian methods.
	
	In model-agnostic analyses the EOS is represented by a flexible stochastic process, most often a Gaussian process (GP) for the speed of sound. The process is conditioned on chiral effective field theory ($\chi$EFT) at low densities and, optionally, on perturbative QCD (pQCD) at asymptotically high densities~\cite{Annala2020,Legred2021,Gorda2023,Annala2023,Finch2025}. Such analyses have shown, for example, that the squared speed of sound $c_s^2$ exceeds the conformal value $1/3$ inside NSs and decreases again in the cores of the most massive ones~\cite{Annala2020,Legred2021,Annala2023}. Which degrees of freedom are responsible for this behavior cannot be answered within this approach.
	
	In a physics-informed analysis the EOS is computed from a microscopic model, and the model parameters are varied. The conclusions are then conditioned on the model, but each point of the posterior can be translated into an onset density of deconfinement, a coupling constant or the size of a quark core. In Ref.~\cite{Ayriyan2026} we performed such an analysis for hybrid NSs whose hadronic part is described by the relativistic density functional DD2Y-T with hyperons and whose quark core is described by the three-flavor nonlocal Nambu--Jona-Lasinio (NJL) model of color-flavor-locked (CFL) quark matter with vector repulsion and diquark pairing~\cite{Ivanytskyi2022CFL}. Due to the nonlocal interaction this model is asymptotically conformal, $c_s^2\to1/3$ from below, in agreement with pQCD. It was found that hybrid EOSs with an early onset of deconfinement are statistically preferred over the purely hadronic DD2Y-T EOS.
	
	In the present work we confront this physics-informed posterior with two public GP ensembles, the one of Gorda, Komoltsev and Kurkela~\cite{Gorda2023,Annala2023,KomoltsevZenodo} and the unified ensemble of Finch et al.~\cite{Finch2025,FinchZenodo}. The question we address is whether the region of the mass-radius diagram selected by the agnostic analyses can be reproduced by the hybrid EOSs and, if so, to which values of the quark-matter couplings this region corresponds.
	
	The paper is organized as follows. In Section~\ref{sec:methods} we summarize the analyses, the data selection and the compressed observables used for the comparison. The results for the mass-radius relation, the speed of sound and the overlap in the parameter space are presented in Section~\ref{sec:results} and discussed in Section~\ref{sec:discussion}. Section~\ref{sec:conclusions} gives the conclusions.

	\section{Methodology}\label{sec:methods}
	
	\subsection{Physics-Informed Analysis of Hybrid Stars}\label{sec:hybrid}
	
	We use the set of hybrid EOSs and the posterior probabilities of Ref.~\cite{Ayriyan2026}, which are only briefly summarized here. The hadronic phase is described by the relativistic density functional DD2Y-T~\cite{TypelDD2YT}. Its degrees of freedom are nucleons, hyperons and electrons in $\beta$-equilibrium; the model respects the low-density $\chi$EFT constraints and reproduces the properties of nuclear matter at saturation. Quark matter is described by the three-flavor nonlocal NJL model with scalar, vector and diquark interaction channels in the CFL phase~\cite{Ivanytskyi2022CFL}. With the vacuum parameters fixed as in Ref.~\cite{Ayriyan2026}, the quark EOS depends on two dimensionless couplings, the vector coupling $\etaV=G_V/G_S$ and the diquark coupling $\etaD=G_D/G_S$, which were varied on the grid $\etaD=0.20(0.01)0.50$ and $\etaV=0.50(0.02)1.20$. The quark-hadron transition is described by the Maxwell construction, and only quark EOSs providing a positive density jump at an onset above $n_0$ are retained. In the quark phase $c_s^2$ becomes superconformal right after the transition, reaches $c_s^2\simeq0.40$ at $\varepsilon\simeq500$~MeV/fm$^3$ and then slowly approaches $1/3$ from below~\cite{Ayriyan2026,Ivanytskyi2022CFL}.
	
	The posterior probability $p_i\equiv p(\etaV,\etaD|\mathcal{D})$ of each grid point $i$ was obtained in Ref.~\cite{Ayriyan2026} with a uniform prior. The NICER likelihoods are kernel density estimates of the mass-radius posteriors integrated along the mass-radius curve of a given EOS, and the GW170817 likelihood is constructed in the same way from the tidal deformabilities. Here we use only the \emph{basic set} of Ref.~\cite{Ayriyan2026}: PSR J0030+0451~\cite{Miller2019}, PSR J0740+6620~\cite{Dittmann2024}, PSR J0437--4715~\cite{Choudhury2024}, PSR J0614--3329~\cite{Mauviard2025} and GW170817~\cite{Abbott2018}. The mass of PSR J0348+0432 is excluded, since a recent timing analysis gave a value about 10\% lower than the original one~\cite{Saffer2024}.
	
	For a large part of the $(\etaV,\etaD)$ grid the deconfinement onset lies at energy densities $\varepsilon_H\gtrsim770$~MeV/fm$^3$, i.e., above the central energy density of the DD2Y-T star with $1.8\msun$ and often also with $2\msun$. The mass-radius relations of these 65 EOSs coincide with the DD2Y-T one within $0.02$~km at all masses, and they differ from it at most by a tiny hybrid branch at the top of the sequence. As a result, in any distribution of a derived quantity the hadronic mass-radius relation would be counted 65 times. We therefore replace these EOSs by a single representative of the hadronic EOS, which leaves 231 distinct EOSs, and renormalize the posterior. After this step the ratio of the posterior probability of the most probable hybrid EOS to the one of DD2Y-T equals 18.7, i.e., the value of Ref.~\cite{Ayriyan2026} is reproduced. For the basic set the maximum a posteriori (MAP) EOS corresponds to $(\etaV,\etaD)=(0.64,0.36)$. Its onset energy density is $\varepsilon_H=155$~MeV/fm$^3$ ($n_H=1.02\,n_0$), the onset mass is $0.25\msun$ and $M_{\rm max}=1.995\msun$.
	
	\subsection{Model-Agnostic Ensembles}\label{sec:agnostic}
	
	The GP ensemble of Komoltsev, Kurkela and Gorda~\cite{KomoltsevZenodo} was released together with Ref.~\cite{Annala2023} and contains $1.2\times10^5$ EOSs; its prior is constructed as in Ref.~\cite{Gorda2023}. For brevity we refer to it as the ensemble of Gorda et al. The EOSs are drawn from a GP for $\phi(n)=-\ln(1/c_s^2-1)$ as a function of baryon density with hierarchical hyperparameters, conditioned on $\chi$EFT up to $1.1\,n_0$ and extended up to $10\,n_0$~\cite{Gorda2023}. For every EOS the data release provides the mass-radius relation and separate likelihoods for the X-ray measurements, for the mass of PSR J0348+0432, for GW170817 and for the pQCD constraint of Ref.~\cite{Komoltsev2022} imposed at $10\,n_0$. The EOSs are prior samples, and posterior quantities are therefore obtained with importance weights equal to the product of the likelihoods. We drop the J0348+0432 factor everywhere and consider two variants, ``astro+QCD'' and ``astro only''. Without this factor the mass constraint comes from the NICER measurement of PSR J0740+6620, which enters the X-ray likelihood together with the radio mass of this pulsar. Besides the NICER results for PSR J0030+0451~\cite{Riley2019} and PSR J0740+6620~\cite{Miller2021}, the X-ray likelihood of this ensemble includes seven quiescent low-mass X-ray binaries (qLMXBs)~\cite{Shaw2018,Steiner2018} and three X-ray bursters~\cite{Nattila2016,Nattila2017}, see Ref.~\cite{Annala2023} for details, while PSR J0437--4715 and PSR J0614--3329 were not available.
	
	\begin{table}[H]
		\caption{Observational constraints used in the three analyses compared in this work. The references are those of the measurements or, where an analysis does not rely on a single one, of the work in which the corresponding likelihood is described.\label{tab:data}}
		\begin{adjustwidth}{-\extralength}{0cm}
			\begin{tabularx}{\fulllength}{>{\raggedright\arraybackslash}LLLL}
				\toprule
				\textbf{Constraint} & \textbf{Hybrid (basic set)} & \textbf{Gorda et al.} & \textbf{Finch et al.}\\
				\midrule
				J0030+0451 ($M$--$R$) & \checkmark\ (Miller 2019~\cite{Miller2019}) & \checkmark\ (Riley 2019~\cite{Riley2019}) & \checkmark\ (Miller 2019~\cite{Miller2019}) \\ 
				J0740+6620 ($M$--$R$) & \checkmark\ (Dittmann 2024~\cite{Dittmann2024}) & \checkmark\ (Miller 2021~\cite{Miller2021}) & \checkmark\ (Miller 2021~\cite{Miller2021}) \\ 
				J0437--4715 ($M$--$R$) & \checkmark\ (Choudhury 2024~\cite{Choudhury2024}) & -- & \checkmark\ (Choudhury 2024~\cite{Choudhury2024}) \\ 
				J0614--3329 ($M$--$R$) & \checkmark\ (Mauviard 2025~\cite{Mauviard2025}) & -- & -- \\ 
				qLMXBs and\newline X-ray bursters & -- & \checkmark\ (Annala 2023~\cite{Annala2023}) & -- \\ 
				GW170817 & \checkmark\ (Abbott 2018~\cite{Abbott2018}) & \checkmark with remnant\newline (Abbott 2018~\cite{Abbott2018};\newline Annala 2023~\cite{Annala2023}) & \checkmark\ (Finch 2025~\cite{Finch2025}) \\ 
				pQCD & built into the model\newline (Ivanytskyi 2025~\cite{Ivanytskyi2022CFL}) & likelihood at $10\,n_0$\newline (Komoltsev 2022~\cite{Komoltsev2022}) & in the unified prior\newline (Finch 2025~\cite{Finch2025}) \\ 
				J0348+0432 mass & -- & -- (omitted) & -- (omitted) \\
				\bottomrule
			\end{tabularx}
		\end{adjustwidth}
	\end{table}
	
	The ensemble of Finch et al.~\cite{Finch2025,FinchZenodo} contains $5.4\times10^4$ draws of a ``unified'' GP extending continuously from the crust to pQCD densities. The per-observation log-weights given in the data release allow us to combine J0030+0451~\cite{Miller2019}, J0740+6620 (mass-radius)~\cite{Miller2021}, J0437--4715~\cite{Choudhury2024} and GW170817. J0348+0432, GW190425 and the separate radio mass of J0740+6620 are omitted; the latter is already used as a prior in the NICER analysis. The effective sample size is about 9200.
	
	Table~\ref{tab:data} lists the constraints entering the three analyses. They overlap strongly but are not identical, and we come back to this point in Section~\ref{sec:discussion}.
	
	\subsection{Compressed Observables: Radius $R_{1.4}$ and Tilt of the Mass-Radius Relation}\label{sec:levtilt}
	
	The three analyses are formulated in different parameter spaces, and a direct comparison of their posteriors is possible only for derived quantities. For every EOS of every ensemble we compute the radius $R(M)$ on a common grid of masses, the maximum mass $M_{\rm max}$ and $c_s^2(\varepsilon)$ up to the central energy density of the maximum-mass configuration. For a derived quantity $x$ the posterior probability that it belongs to a region $B$ is obtained as
	\begin{equation}
		P(x\in B\,|\,\mathcal{D}) = \frac{\sum w_i\,\mathbbm{1}_B(x_i)}{\sum w_i},
		\label{eq:pushforward}
	\end{equation}
	where $B$ is a region in the space of values of $x$,
	$x_i$ is the value of $x$ for the $i$-th EOS, and $w_i$ is its weight such as the posterior
	probability $p_i$ for the hybrid EOSs and the importance weight (product of the likelihoods)
	for the GP draws. Weighted quantiles and highest-posterior-density (HPD) regions follow from
	Eq.~(\ref{eq:pushforward}).
	
	The analyses are compared in terms of two characteristics of the mass-radius relation in the observed mass range, namely the radius of a typical neutron star and the change of the radius with the mass, which we take as
	\begin{equation}
		\Rcanonic\equiv R(1.4\msun),\qquad
		\text{tilt:}\quad \tilt\equiv R(1.8\msun)-R(1.2\msun).
		\label{eq:leveltilt}
	\end{equation}
	A tilt close to zero corresponds to an almost vertical mass-radius relation. The radii $R_{1.4}$ and $R_{2.0}$ and their difference have been used as markers of the EOS stiffness~\cite{Drischler2021,Legred2021,Rutherford2024,Ofengeim2026}. The slope of the mass-radius curve as a quantity that constrains the EOS was analyzed in Ref.~\cite{Ferreira2024} with a model-independent set of piecewise-polytropic EOSs, where the sign of $dM/dR$ at $1.2$, $1.4$ and $1.8\msun$ was related to the radius of a $2\msun$ star and to the maximum mass. We evaluate the tilt at $1.8\msun$ and not at $2.0\msun$ because many hybrid EOSs have $M_{\rm max}\approx2.0\msun$. Close to the maximum mass the radius drops rapidly while the mass hardly changes; $R(2.0\msun)$ would therefore measure the distance to $M_{\rm max}$ and not the shape of the curve. For example, for the MAP EOS $R(1.8\msun)-R(1.4\msun)=+0.04$~km, whereas $R(M_{\rm max})-R(1.4\msun)=-0.62$~km. The maximum mass is considered separately.
	
	The 68\%, 95\% and 99.7\% HPD regions of the agnostic posteriors in the $(\Rcanonic,\tilt)$ plane are constructed from smoothed two-dimensional weighted histograms, and each hybrid EOS is classified according to the position of its point $(\Rcanonic,\tilt)$ with respect to these regions.
	
	As a measure of the correspondence between two posteriors $p$ and $q$ in the $(\Rcanonic,\tilt)$ plane we use the Bhattacharyya coefficient~\cite{Bhattacharyya1943,Nielsen2011}
	\begin{equation}
		\mathrm{BC}(p,q)=\int\!\sqrt{p(\Rcanonic,\tilt)\,q(\Rcanonic,\tilt)}\;d\Rcanonic\,d\tilt ,
		\label{eq:BC}
	\end{equation}
	which is equal to unity for identical distributions and to zero for distributions that do not overlap. The densities $p$ and $q$ are estimated from the weighted sets of EOSs with a Gaussian kernel of width $0.08$~km in $\Rcanonic$ and $0.05$~km in $\tilt$.

	\section{Results}\label{sec:results}
	
	\subsection{Mass-Radius Relations}
	
\begin{figure}[H]
		\begin{adjustwidth}{-\extralength}{0cm}
			\centering
			\includegraphics[width=\linewidth]{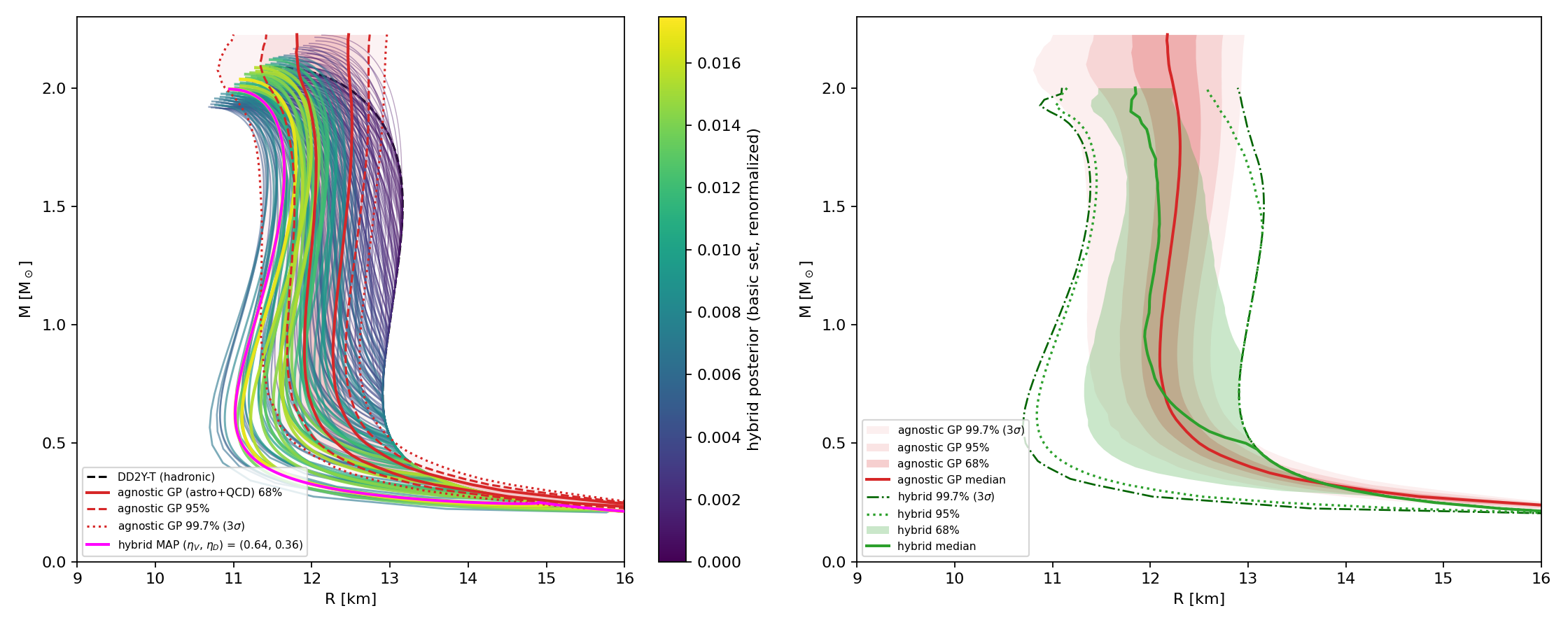}\\[2mm]
			\includegraphics[width=\linewidth]{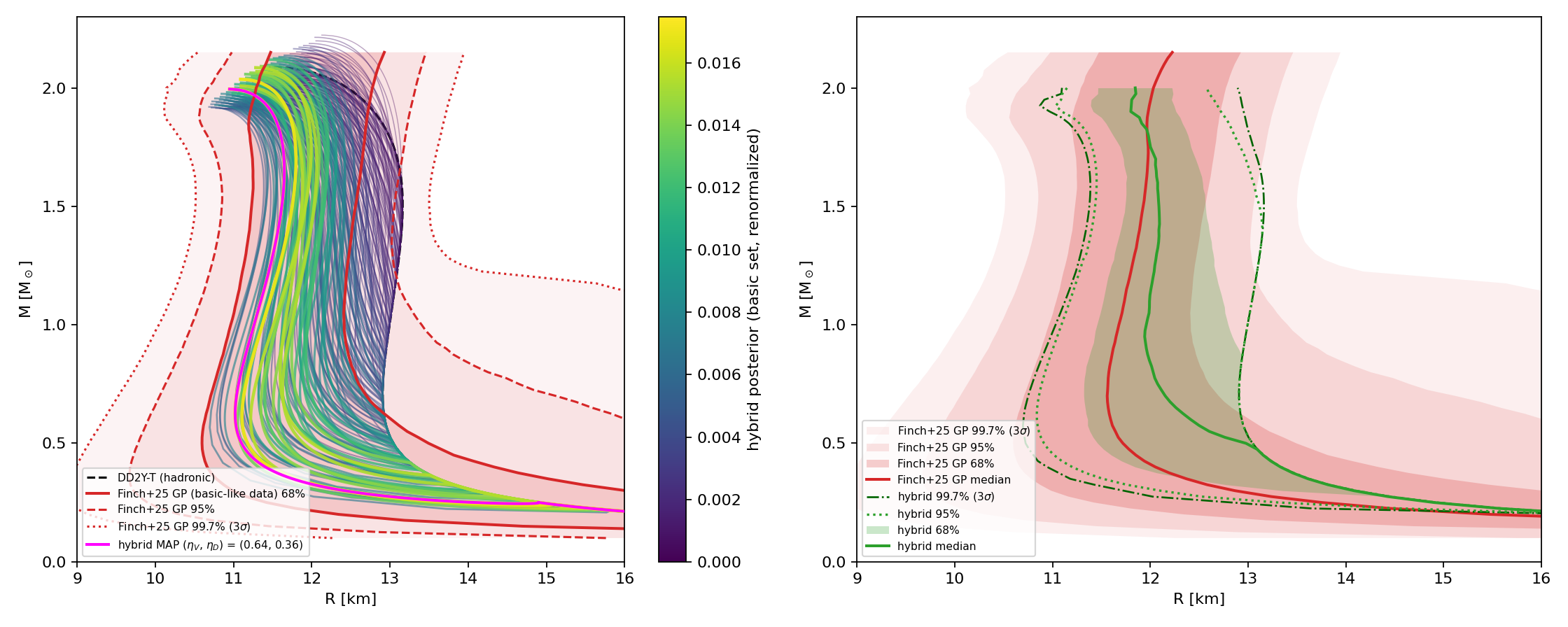}
		\end{adjustwidth}
		\caption{Mass-radius relations of the hybrid EOSs (basic set; color, posterior probability; magenta, MAP) compared with the agnostic ensembles of Gorda et al.~\cite{Gorda2023,KomoltsevZenodo} (astro+QCD, without J0348+0432; upper row) and of Finch et al.~\cite{Finch2025,FinchZenodo} (lower row). Agnostic credible regions: 68\% (solid), 95\% (dashed), 99.7\% (dotted). Right panels: credible bands of $R$ at fixed $M$ for the agnostic (red) and hybrid (green) posteriors, shown where more than half of the posterior weight reaches the given mass. \label{fig:MR}}
	\end{figure}

	Figure~\ref{fig:MR} shows the mass-radius relations of the hybrid EOSs, colored according to their posterior probability, together with the 68\%, 95\% and 99.7\% credible regions of the two agnostic ensembles. The right panels compare the credible bands of the radius at fixed masses. The corresponding numbers are listed in Table~\ref{tab:quantiles}.
	
	As it is seen from the upper row of Figure~\ref{fig:MR}, up to about $1.6\msun$ the median radii of the hybrid and of the Gorda et al. posteriors differ by $0.1$--$0.15$~km only, and both relations are almost vertical. The hybrid band is two to three times wider, which reflects the weak discriminating power of the basic set within the hybrid family; below $\sim1.6\msun$ it contains the 68\% band of Gorda et al. At larger masses the hybrid relations bend towards smaller radii. This is due to their lower maximum masses, $M_{\rm max}=2.00^{+0.08}_{-0.06}\msun$ compared with $2.23^{+0.14}_{-0.12}\msun$ for Gorda et al.
	
	The posterior of Finch et al. is considerably broader and slightly more compact, $\Rcanonic=11.89^{+0.62}_{-0.69}$~km. The most probable hybrid relations follow the central part of its 68\% band. Only the upper edge of the hybrid 68\% band, populated by nearly hadronic relations, extends $0.1$--$0.4$~km beyond it.
	
	The DD2Y-T relation with $\Rcanonic=13.15$~km lies outside the 99.7\% region of Gorda et al. and at the 95\% boundary of Finch et al. In other words, the relativistic hadronic EOS with hyperons does not reach the radii preferred by the agnostic analyses at intermediate masses, whereas hybrid EOSs with an early onset of deconfinement do. At $0.5$--$0.8\msun$ the early-onset hybrid relations go to radii well below the agnostic bands, and the 95\% hybrid region extends down to about $10.8$~km. This difference between a Maxwell transition at $n\simeq n_0$ and smooth GP EOSs is the largest one in the whole mass range.
	
	\begin{table}[H]
		\caption{Posterior medians and 68\% credible intervals of the radius at fixed mass, of the tilt $\tilt$ and of the maximum mass. Radii in km, masses in M$_\odot$. J0348+0432 is excluded in all analyses; the hybrid posterior corresponds to the basic set with the hadronic duplicates merged. The last two rows are single EOSs: the most probable (MAP) hybrid EOS with $(\etaV,\etaD)=(0.64,0.36)$ and the hadronic EOS DD2Y-T. For the hybrid MAP EOS, whose maximum mass is negligibly below $2.0\msun$, the radius of the maximum-mass configuration is given in the $R(2.0)$ column. For the hybrid MAP EOS, $R(M_{\rm max})=10.95$~km at $M_{\rm max}=1.995\msun$.\label{tab:quantiles}}
		\begin{adjustwidth}{-\extralength}{0cm}
			\begin{tabularx}{\fulllength}{lCCCCCC}
				\toprule
				\textbf{Analysis} & $\boldsymbol{R(1.0)}$ & $\boldsymbol{R(1.4)}$ & $\boldsymbol{R(1.8)}$ & $\boldsymbol{R(2.0)}$ & $\boldsymbol{\tilt}$ & $\boldsymbol{M_{\rm max}}$\\
				\midrule
				Gorda et al., astro+QCD & $12.11^{+0.18}_{-0.20}$ & $12.24^{+0.18}_{-0.22}$ & $12.30^{+0.21}_{-0.26}$ & $12.24^{+0.25}_{-0.34}$ & $+0.14^{+0.11}_{-0.15}$ & $2.23^{+0.14}_{-0.12}$\\
				Gorda et al., astro only & $12.10^{+0.18}_{-0.19}$ & $12.23^{+0.18}_{-0.20}$ & $12.33^{+0.21}_{-0.25}$ & $12.31^{+0.24}_{-0.31}$ & $+0.17^{+0.11}_{-0.14}$ & $2.40^{+0.15}_{-0.18}$\\
				Finch et al. & $11.68^{+0.73}_{-0.72}$ & $11.89^{+0.62}_{-0.69}$ & $11.97^{+0.71}_{-0.76}$ & $12.03^{+0.74}_{-0.74}$ & $+0.25^{+0.36}_{-0.54}$ & $2.17^{+0.22}_{-0.17}$\\
				Hybrid posterior & $11.96^{+0.84}_{-0.51}$ & $12.09^{+0.51}_{-0.39}$ & $11.98^{+0.40}_{-0.36}$ & $11.85^{+0.37}_{-0.39}$ & $-0.06^{+0.22}_{-0.32}$ & $2.00^{+0.08}_{-0.06}$\\
				Hybrid MAP EOS $(0.64,0.36)$ & 11.47 & 11.57 & 11.60 & 10.95  & $+0.17$ & 1.995\\
				DD2Y-T (hadronic) & 13.00 & 13.15 & 12.99 & 12.46 & $-0.10$ & 2.09\\
				\bottomrule
			\end{tabularx}
		\end{adjustwidth}
	\end{table}
	
	\subsection{Radius and Tilt}
	
\begin{figure}[H]
		\begin{adjustwidth}{-\extralength}{0cm}
			\centering
			\includegraphics[width=\linewidth]{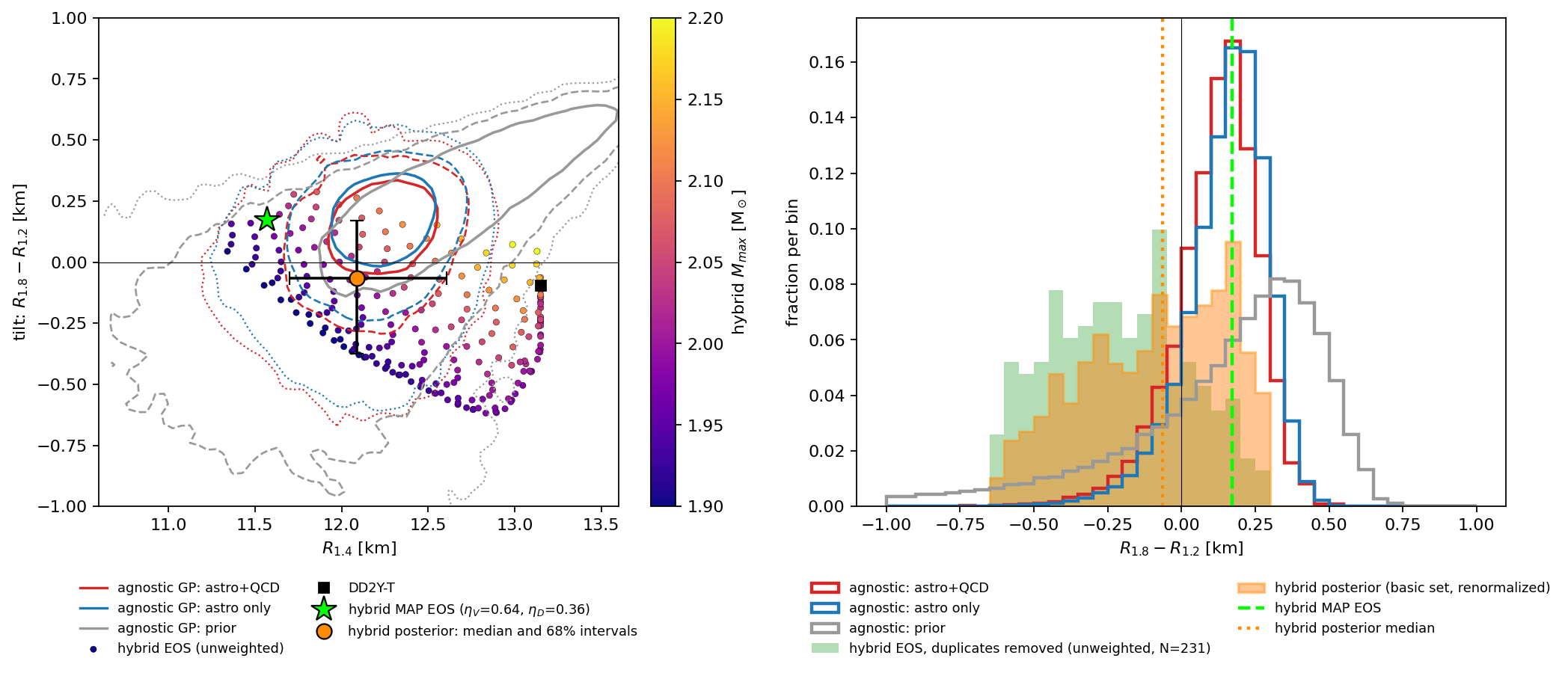}\\[2mm]
			\includegraphics[width=\linewidth]{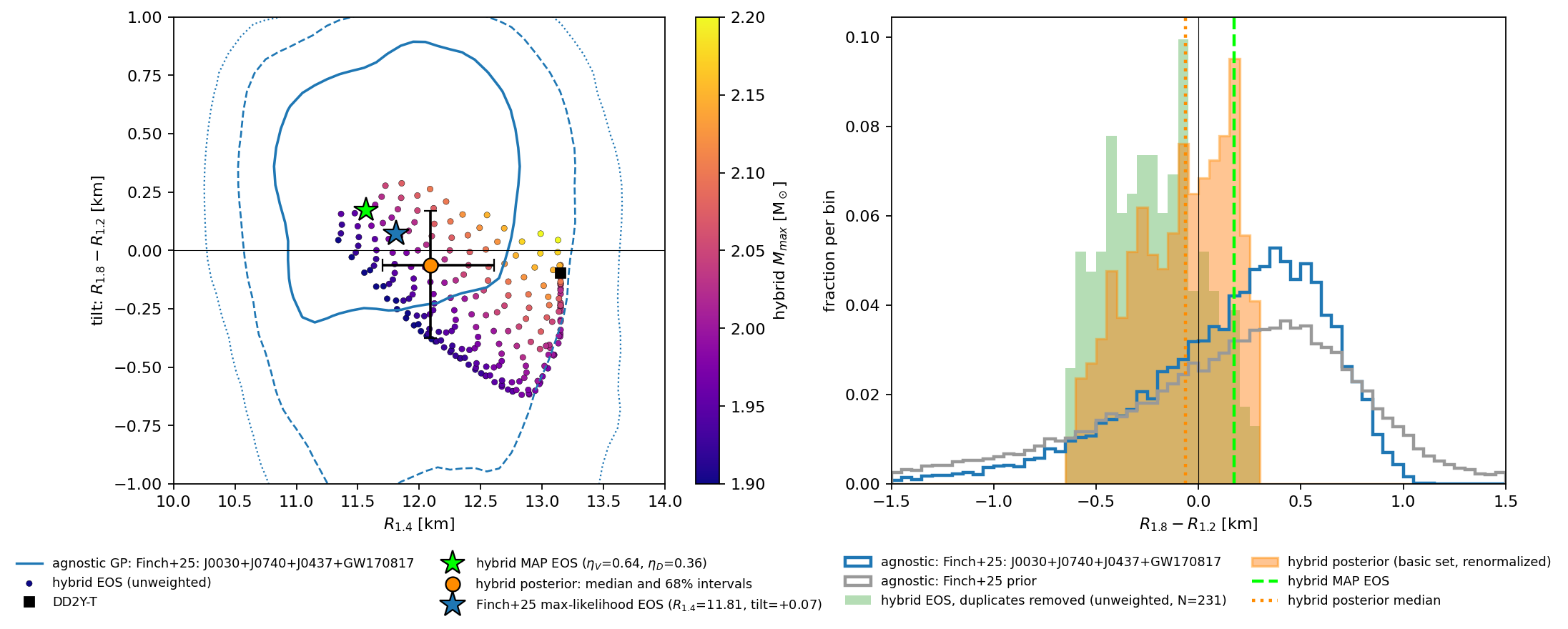}
		\end{adjustwidth}
		\caption{Radius $\Rcanonic$ and tilt $\tilt=R(1.8)-R(1.2)$ of the mass-radius relations. Upper row: Gorda et al. (red, astro+QCD; blue, astro only; gray, GP prior). Lower row: Finch et al. (blue, posterior; gray, prior). Left panels: HPD regions (68\% solid, 95\% dashed, 99.7\% dotted) and hybrid EOSs colored by $M_{\rm max}$; the green star marks the hybrid MAP EOS, the orange circle with error bars shows the medians and 68\% intervals of the hybrid posterior, the square marks DD2Y-T and the blue star marks the maximum-likelihood draw of Finch et al. Right panels: marginal distributions of the tilt; green, unweighted hybrid grid; orange, hybrid posterior (basic set); the vertical lines show the tilt of the hybrid MAP EOS (dashed) and the median of the hybrid posterior (dotted). \label{fig:leveltilt}}
	\end{figure}

	The posteriors in the $(\Rcanonic,\tilt)$ plane and the marginal distributions of the tilt are shown in Figure~\ref{fig:leveltilt}. For Gorda et al. the data reduce the broad GP prior to a compact region around $\Rcanonic\simeq12.2$~km with a small positive tilt, i.e., the radius grows by $0.1$--$0.2$~km between $1.2$ and $1.8\msun$. The MAP hybrid EOS has exactly this tilt, $\tilt=+0.17$~km, but a smaller radius, $\Rcanonic=11.57$~km, so that it lies between the 95\% and 99.7\% contours. The posterior of Finch et al. is much broader, and the MAP hybrid EOS is inside its 68\% region. It is remarkable that the maximum-likelihood draw of this ensemble ($\Rcanonic=11.81$~km, $\tilt=+0.07$~km) lies close to the hybrid MAP.
	
	Note that the MAP is a single EOS, while the medians of the hybrid posterior, $\Rcanonic=12.09$~km and $\tilt=-0.06$~km (Table~\ref{tab:quantiles} and the circle with error bars in Figure~\ref{fig:leveltilt}), characterize the whole distribution. The latter is broad and asymmetric, because the EOSs with a later onset of deconfinement have larger radii and, for low $M_{\rm max}$, negative tilts. The point of the medians lies inside the 95\% region of Gorda et al. and inside the 68\% region of Finch et al.
	
	Within the hybrid family a positive tilt is obtained when deconfinement sets in well below $1.2\msun$, so that the stars of $1.2$ and $1.8\msun$ both belong to the hybrid branch; with one marginal exception ($\tilt=+0.04$~km) the onset masses are then below $0.7\msun$. For an onset above $1.2\msun$ the star of $1.2\msun$ is hadronic and the tilt is negative, from $-0.57$ to $-0.01$~km. A positive tilt also becomes more frequent with increasing $M_{\rm max}$ (see the color coding in the left panels of Figure~\ref{fig:leveltilt}). The EOSs with a late onset or a low $M_{\rm max}$ produce the tail of the hybrid posterior towards negative tilts. Such a correlation agrees with the model-independent result of Ref.~\cite{Ferreira2024} that EOSs with a negative slope of the mass-radius curve have lower maximum masses. It was also noted there that the onset of hyperons or of deconfined quark matter can shift the change of the sign of the slope to smaller masses.
	
	The two agnostic ensembles constrain the tilt very differently. For Finch et al. the posterior of the tilt is only moderately narrower than the prior. The almost mass-independent radius found with the ensemble of Gorda et al. thus does not follow from the NICER and GW170817 data alone; the GP prior, the pQCD input and the additional X-ray sources of Ref.~\cite{Annala2023} contribute to it.
	
	The correspondence between the posteriors is quantified by the Bhattacharyya coefficient of Eq.~(\ref{eq:BC}). We obtain $\mathrm{BC}=0.68$ for the hybrid posterior and that of Gorda et al. (astro+QCD), $\mathrm{BC}=0.55$ for the hybrid posterior and that of Finch et al., and $\mathrm{BC}=0.54$ for the two agnostic posteriors. Thus, the physics-informed posterior is as close to each of the agnostic posteriors as they are to each other. The deviation from unity reflects the different widths of the distributions (the standard deviation of $\Rcanonic$ is $0.21$~km for Gorda et al., $0.44$~km for the hybrid EOSs and $0.61$~km for Finch et al.) as well as the shift of the hybrid posterior towards smaller tilts. Since the hybrid posterior is defined on a discrete grid, the coefficients depend on the kernel width; a change of the widths by a factor of 1.5 changes them by about $0.05$.
	
	\subsection{Speed of Sound}\label{sec:cs2}
	
\begin{figure}[H]
		\begin{adjustwidth}{-\extralength}{0cm}
			\centering
			\includegraphics[width=\linewidth]{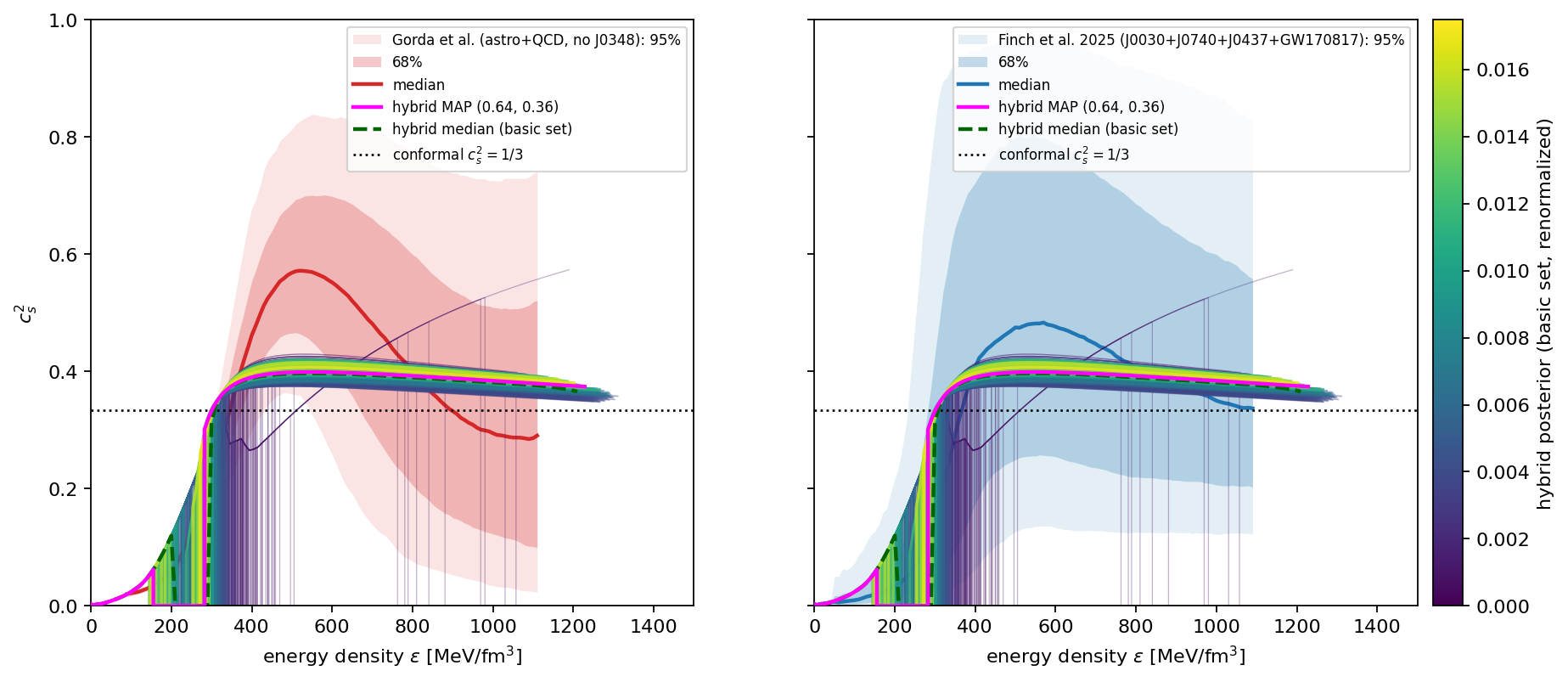}
		\end{adjustwidth}
		\caption{Squared speed of sound inside stable stars ($\varepsilon\le\varepsilon_c(M_{\rm max})$) for the hybrid EOSs (color, posterior probability; magenta, MAP; dashed green, posterior median) compared with the 68\% and 95\% bands and the medians of Gorda et al. (left) and Finch et al. (right). Agnostic bands are shown where more than half of the posterior weight is inside stable stars. The dotted line indicates the conformal value $1/3$. \label{fig:cs2}}
	\end{figure}

	Figure~\ref{fig:cs2} and Table~\ref{tab:cs2} compare the squared speed of sound inside stable stars. In all three cases the matter is soft up to $\varepsilon\approx300$~MeV/fm$^3$ and stiffens rapidly above the conformal value at higher densities. In the hybrid EOSs the softening is due to the Maxwell construction: at constant pressure the energy density jumps from $\varepsilon_H$ to $\varepsilon_Q$, so that $c_s^2=dp/d\varepsilon=0$ formally on the interval $\varepsilon_H<\varepsilon<\varepsilon_Q$, while matter with such energy densities is absent in the star. For the most probable hybrid EOSs this interval lies at $\varepsilon\simeq150$--$300$~MeV/fm$^3$. A GP with a correlation length of the order of $n_0$ cannot reproduce a jump of the energy density at constant pressure. In the agnostic ensembles the same softening (meaning a small increase of pressure over a finite interval of energy density) is realized by a smooth region of small but nonzero $c_s^2$. For the mass-radius relation the two realizations are similar, which is one reason why mass-radius data alone hardly distinguish a weak first-order transition from a smooth softening~\cite{Alford2005,Komoltsev2024}. Note that a construction with a mixed phase, like the replacement interpolation of Ref.~\cite{Ayriyan2018}, which mimics the effect of pasta structures, gives a finite $c_s^2$ in the transition region and is therefore expected to be closer to the smooth agnostic behavior.
	
	\begin{table}[H]
		\caption{Posterior medians and 68\% credible intervals of $c_s^2$ at fixed energy density.\label{tab:cs2}}
		\begin{tabularx}{\textwidth}{lCCC}
			\toprule
			$\boldsymbol{\varepsilon}$ \textbf{[MeV/fm}$^{\boldsymbol 3}$\textbf{]} & \textbf{Gorda et al.} & \textbf{Finch et al.} & \textbf{Hybrid}\\
			\midrule
			200 & 0.06 (0.05--0.07) & 0.03 (0.01--0.08) & density jump \\
			300 & 0.22 (0.18--0.26) & 0.15 (0.05--0.43) & 0.31 (0--0.33) \\
			500 & 0.57 (0.47--0.69) & 0.48 (0.25--0.80) & 0.40 (0.38--0.41) \\
			750 & 0.44 (0.25--0.63) & 0.43 (0.23--0.71) & 0.39 (0.38--0.41) \\
			1000 & 0.29 (0.12--0.51) & 0.35 (0.21--0.60) & 0.38 (0.37--0.39) \\
			\bottomrule
		\end{tabularx}
	\end{table}

	Above the transition the shapes are different. The agnostic posteriors have a pronounced peak at $\varepsilon\simeq500$~MeV/fm$^3$, with $c_s^2\simeq0.57$ for Gorda et al. and $0.48$ for Finch et al., followed by a decrease that is stronger when the pQCD input is included. The hybrid EOSs have a broad plateau $c_s^2\simeq0.38$--$0.41$ slowly decreasing towards $1/3$. This plateau is inside the 68\% band of Finch et al. at all densities. In the case of Gorda et al. it is below the 68\% band (but inside the 95\% band) at $\varepsilon\simeq500$~MeV/fm$^3$ and inside the 68\% band for $\varepsilon\gtrsim750$~MeV/fm$^3$. The higher agnostic peak correlates with the higher agnostic maximum masses of Table~\ref{tab:quantiles}.
	
	The hybrid band above $400$~MeV/fm$^3$ is very narrow. This is a property of the microscopic model: in the nonlocal NJL model with CFL pairing $c_s^2$ of quark matter depends only weakly on $\etaV$ and $\etaD$. The data select the onset and the strength of the phase transition, whereas the form of $c_s^2$ at high densities is fixed by the model.

	\subsection{Overlap in the Plane of the Couplings}
	
\begin{figure}[H]
		\begin{adjustwidth}{-\extralength}{0cm}
			\centering
			\includegraphics[width=\linewidth]{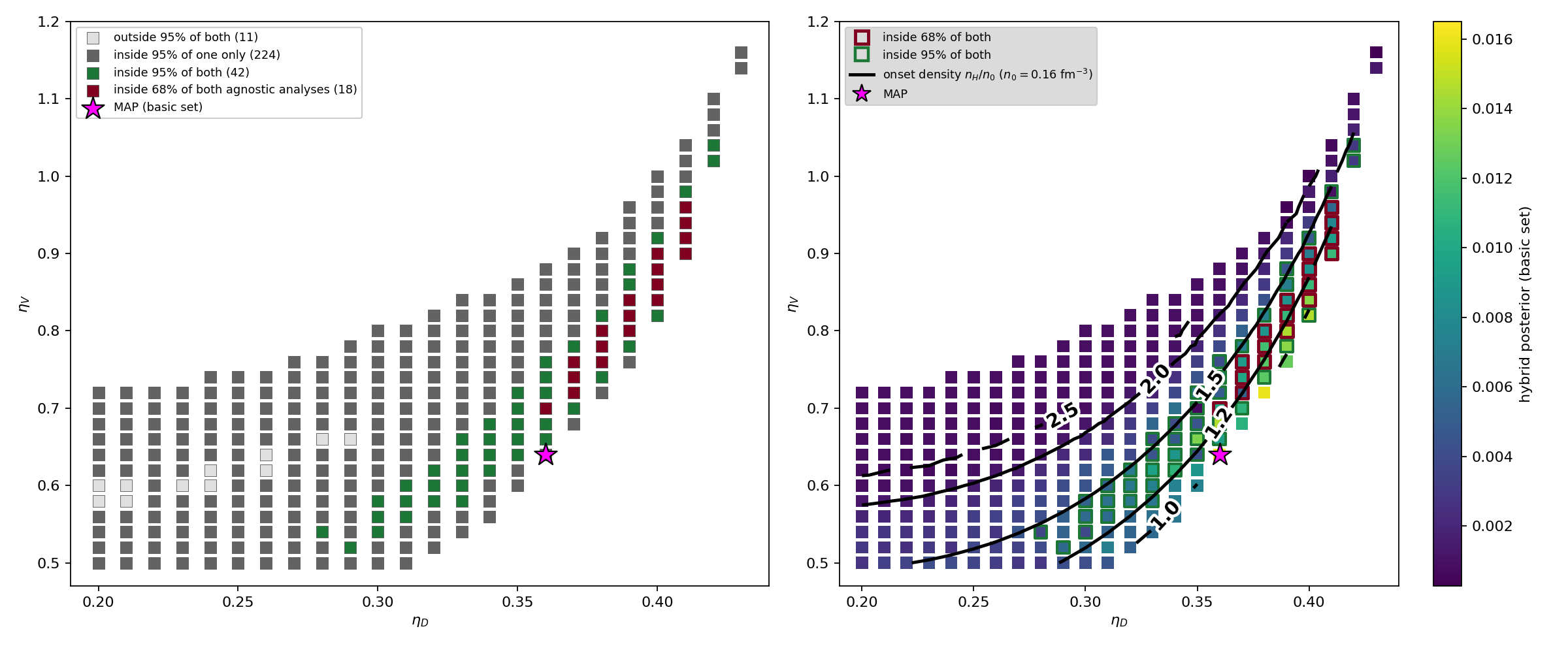}
		\end{adjustwidth}
		\caption{Overlap of the hybrid EOSs with the agnostic posteriors in the plane of the diquark ($\etaD$) and vector ($\etaV$) couplings. Left: classification according to the position of $(\Rcanonic,\tilt)$ with respect to the HPD regions of Gorda et al. and Finch et al. Right: posterior probability of the hybrid EOSs (basic set); burgundy and green frames mark the EOSs inside the 68\% and 95\% regions of both agnostic posteriors, black lines are contours of the onset density $n_H/n_0$ ($n_0=0.16$~fm$^{-3}$). The star marks the MAP. \label{fig:overlap}}
	\end{figure}

	Below we map the comparison in the $(\Rcanonic,\tilt)$ plane onto the couplings of the quark-matter model. Each hybrid EOS is assigned to one of four categories depending on whether its point $(\Rcanonic,\tilt)$ is inside the 68\% or 95\% HPD regions of both agnostic posteriors, of only one of them, or of neither. The result is shown in Figure~\ref{fig:overlap} and summarized in Table~\ref{tab:overlap}. The right panel of Figure~\ref{fig:overlap} also shows the hybrid posterior and the contours of the onset baryon density $n_H/n_0$.
	
	The EOSs inside the 68\% regions of both agnostic posteriors form a narrow band along the upper boundary of the allowed region, $\etaD\simeq0.36$--$0.41$ and $\etaV\simeq0.70$--$0.96$. The band runs along the contours of the onset density. This means that the agnostic posteriors fix mainly the onset of deconfinement, while $\etaV$ can change along the band. The band coincides with the ridge of the highest posterior probability of the physics-informed analysis. The MAP, $(0.64,0.36)$, lies just outside the band: it is inside the 68\% region of Finch et al. and inside the 99.7\% region of Gorda et al., and its vector coupling is somewhat lower, so that $M_{\rm max}<2.02\msun$. For the EOSs of the band the transition to CFL quark matter occurs at $n_H\simeq(1.0$--$1.4)\,n_0$ ($\varepsilon_H\simeq155$--$215$~MeV/fm$^3$), quark cores appear already in stars of $0.25$--$0.52\msun$, and the vector repulsion is strong enough to provide $M_{\rm max}=2.02$--$2.14\msun$.
	
	Two remarks on this classification are in order. It uses only the two numbers $\Rcanonic$ and $\tilt$, so neither the maximum mass nor the low-mass part of the mass-radius relation enters it. Furthermore, the hybrid posterior is defined on a discrete grid, and the HPD regions of the agnostic ensembles are estimated from smoothed histograms, so the exact membership of EOSs close to a boundary depends on the smoothing.
	
	\begin{table}[H]
		\caption{Classification of the hybrid EOSs according to their overlap with the agnostic posteriors in the $(\Rcanonic,\tilt)$ plane. $P$ is the posterior weight (basic set, hadronic duplicates merged); $n_H$ is the onset density and $M_{\rm on}$ is the mass of the star in whose center deconfinement starts.\label{tab:overlap}}
		\begin{adjustwidth}{-\extralength}{0cm}
			\begin{tabularx}{\fulllength}{lCCCCCCC}
				\toprule
				\textbf{Category} & $\boldsymbol N$ & $\boldsymbol P$ & $\boldsymbol{\etaV}$ & $\boldsymbol{\etaD}$ & $\boldsymbol{n_H/n_0}$ & $\boldsymbol{M_{\rm on}}$ \textbf{[M}$_{\boldsymbol\odot}$\textbf{]} & $\boldsymbol{M_{\rm max}}$ \textbf{[M}$_{\boldsymbol\odot}$\textbf{]}\\
				\midrule
				inside 68\% of both & 18 & 0.19 & 0.70--0.96 & 0.36--0.41 & 1.0--1.4 & 0.25--0.52 & 2.02--2.14\\
				inside 95\% of both & 60 & 0.48 & 0.52--1.04 & 0.28--0.42 & 1.0--1.6 & 0.23--0.72 & 1.92--2.17\\
				\bottomrule
			\end{tabularx}
		\end{adjustwidth}
		\tablefooter{The second row includes the first one. The 68\% region of Gorda et al. is entirely contained in the 68\% region of Finch et al.; the latter alone contains 64\% of the hybrid posterior.}
	\end{table}
	
	\section{Discussion}\label{sec:discussion}
	
	We use the intersection of the HPD regions to identify the hybrid EOSs whose $(\Rcanonic,\tilt)$ values fall within both regions; no credibility level of a joint posterior can be assigned to it. The overlap identifies a region in which three analyses with very different priors and EOS models give the same answer, i.e., a region that is robust against the choice of prior and model among the analyses considered here.
	
	The two agnostic ensembles themselves give noticeably different results. The tight constraints on the radius $\Rcanonic$ and the tilt obtained with the ensemble of Gorda et al. are partly due to the GP prior, the pQCD likelihood, the bursters and the seven qLMXBs, for which the H or He atmosphere solution giving a radius of about 12~km was selected~\cite{Annala2023}. At the same time PSR J0437--4715 and PSR J0614--3329, which favor smaller radii, are absent from this ensemble. Note that an independent analysis of the NICER data on PSR J0437--4715, which includes a modulated nonthermal component, gives a broader radius interval of $11.9$--$15.5$~km at the 68\% level~\cite{Miller2026} than the one of Ref.~\cite{Choudhury2024} used here. For this reason the difference of about $0.6$~km between $\Rcanonic$ of the hybrid MAP and the median of Gorda et al. should not be over-interpreted. We did not repeat the analyses with identical data sets. The agreement found here is obtained with different selections of observational constraints, which supports its robustness.
	
	The failure of DD2Y-T can be understood from its density dependence. It is a realistic relativistic functional that agrees with the $\chi$EFT constraints up to the saturation density, but it is too stiff at $(1$--$2)\,n_0$, which gives large radii at $1$--$1.4\msun$. At higher densities the hyperons soften it, so that the radius decreases with the mass for heavy stars. This behavior agrees with the systematics of relativistic mean-field models. At $1.8\msun$ none of the hyperonic and less than 1\% of the nucleonic EOSs of Ref.~\cite{Ferreira2025} have a radius growing with the mass, while this is the case for 20--38\% of the hybrid EOSs with a stiff quark phase in three of the four sets of Ref.~\cite{Albino2026}. A radius that still grows between $1.4$ and $1.8\msun$, as in the posterior of Gorda et al., is therefore more naturally obtained with a stiff quark core than with hadronic matter (within the hybrid family considered here this is the case only for EOSs with a quark core already in stars of $0.2$--$0.7\msun$). An early transition to superconformal CFL quark matter corrects both features at the same time. The density jump reduces the radii at $1$--$1.4\msun$, and the stiff quark phase lets the radius grow at higher masses. This can be viewed as a version of the hyperon puzzle formulated for the radii. Soft nucleonic EOSs without hyperons can produce compact stars of intermediate mass, but typically their radius decreases between $1.4$ and $2\msun$.
	
	The main quantitative difference between the hybrid and the agnostic posteriors is in the maximum mass, and it is connected with the speed of sound discussed above. Including the pQCD input lowers the agnostic $M_{\rm max}$ from $2.40$ to $2.23\msun$ and softens $c_s^2$ at high densities. This moves the agnostic posterior towards the hybrid one, for which the asymptotic conformality is a property of the microscopic model. A direct check would be to apply the pQCD likelihood of Ref.~\cite{Komoltsev2022} to the hybrid EOSs.
	
	All analyses considered here, including that of Ref.~\cite{Brandes2023}, require a stiffening of matter with $c_s^2$ above the conformal value at $n\simeq(2$--$4)\,n_0$, either as a peak~\cite{Gorda2023,Finch2025} or as a plateau~\cite{Brandes2023}; a stiffening above the conformal value was also obtained with a neural-network representation of the EOS~\cite{Fujimoto2020}. One natural explanation is a transition to color-superconducting quark matter, in which the vector repulsion and the diquark pairing provide a superconformal speed of sound right after the transition~\cite{AlvarezCastillo2019,Ayriyan2021,Contrera2022,Shahrbaf2023,Gaertlein2023}. A hadron-quark crossover~\cite{Masuda2016,Kojo2016,Baym2019} and quarkyonic matter~\cite{McLerran2019} are alternatives that mass-radius data do not distinguish from it.
	
	The onset densities found here agree with the most probable onset energy densities $\varepsilon=150$--$300$~MeV/fm$^3$ of Ref.~\cite{Ayriyan2026}. As discussed in Ref.~\cite{Ayriyan2026}, such low onset densities in asymmetric NS matter do not contradict heavy-ion phenomenology, since the onset density strongly depends on isospin asymmetry. Since mass-radius data hardly distinguish a weak first-order transition from a smooth softening (see Section~\ref{sec:cs2}), the onset density obtained above is a statement within the class of models with a Maxwell transition and not evidence for a first-order transition as such. An early onset is also found in other analyses. A GP analysis with an explicit first-order transition, which includes PSR J0614--3329, gives as one of two possibilities an onset below $2\,n_0$ in stars of $0.44^{+0.29}_{-0.22}\msun$~\cite{Tang2025}, and a transition just above the saturation density was obtained in a Bayesian analysis of hybrid stars with a mean-field model of QCD for quark matter~\cite{Albino2026}.
	
	The analysis of Ref.~\cite{Brandes2023} also finds that within the 68\% (95\%) posterior bands only weak transitions with a coexistence interval $\Delta n/n\lesssim0.2$ $(0.3)$ are compatible with the data, $n$ being the density at the end of the interval. For the hybrid EOSs inside the 68\% regions of both agnostic posteriors we obtain $\Delta n/n_Q=0.20$--$0.36$, and $0.44$ for the MAP. These values are close to or somewhat above their bound. Their Bayes factor analysis of small sound speeds refers to minima of $c_s^2$ located beyond its maximum (transitions in the deep core) and their test of disconnected branches does not consider branches below $0.5\msun$. A transition preceding the maximum of $c_s^2$ with an onset mass of $0.25$--$0.5\msun$, as found here, is therefore constrained in the analysis of Brandes et al. by the bound on $\Delta n/n$, which at $n\simeq n_0$ is governed by the $\chi$EFT likelihood applied up to $1.3\,n_0$, i.e., in the density range where the transitions found here occur. Brandes et al. also include PSR J0952--0607 and examine the impact of HESS J1731--347, which are not used here. They note that a softening preceding the maximum of $c_s^2$ is feasible only at low energy densities, $\varepsilon\sim250$--$350$~MeV/fm$^3$, not far above the onsets $\varepsilon_H\simeq155$--$215$~MeV/fm$^3$ found here. In the nonparametric analysis of Essick et al.~\cite{Essick2023}, which finds that the data disfavor only the strongest phase transitions, a transition is identified by a feature in the dependence of the moment of inertia on the stellar mass, and its onset is assigned to the preceding running maximum of the sound speed. The features are classified there for stars with masses above $0.8\msun$, so that the transitions found here are not covered by this classification. The compatibility of such an early onset with $\chi$EFT remains an open question.
	
	\section{Conclusions}\label{sec:conclusions}
	
	We have compared the posterior of a physics-informed Bayesian analysis of hybrid NSs with CFL quark cores with two public model-agnostic GP ensembles, using similar sets of NICER and GW170817 constraints. The main results are as follows.
	\begin{enumerate}
		\item Two numbers, the radius $\Rcanonic$ and the tilt $R(1.8)-R(1.2)$, characterize the position and the shape of the mass-radius relation in the observed mass range and allow a comparison of analyses formulated in different parameter spaces.
		\item In the $(\Rcanonic,\tilt)$ plane 64\% of the hybrid posterior weight lies within the 68\% region of Finch et al. and 19\% within the 68\% region of Gorda et al. The relativistic hadronic EOS DD2Y-T with hyperons lies outside the 99.7\% region of Gorda et al. and at the 95\% boundary of Finch et al.
		\item The hybrid EOSs inside the 68\% regions of both agnostic posteriors correspond to a deconfinement onset at $n_H\simeq(1.0$--$1.4)\,n_0$ in stars of $0.25$--$0.52\msun$, so that all heavier stars have quark cores, and to $M_{\rm max}=2.02$--$2.14\msun$.
		\item The physics-informed and agnostic posteriors differ in the maximum mass, in the height of the sound-speed peak and in the radii of light stars. Measurements of these quantities can discriminate between early deconfinement and smooth EOSs.
	\end{enumerate}
	We suggest quantifying the correspondence between the posteriors obtained with agnostic and physics-informed priors by their Bhattacharyya coefficient in the plane of the radius $\Rcanonic$ and the tilt $\tilt$. It amounts to $0.68$ and $0.55$ for the hybrid posterior and the ensembles of Gorda et al. and Finch et al., respectively, and to $0.54$ for the two agnostic ensembles. A high degree of correspondence means that the agnostic result admits a microscopic interpretation with a deconfinement phase transition in neutron-star interiors.
	
	\vspace{6pt}
	
	\authorcontributions{Conceptualization, A.A. and O.I.; methodology, A.A.; software, A.A.; formal analysis, A.A.; writing---original draft preparation, A.A. and O.I.; writing---review and editing, A.A. and O.I. All authors have read and agreed to the published version of the manuscript.
	}
	
	\funding{The work of O.I. was funded by the National Science Centre under the OPUS call in the Weave programme, project No.~2025/57/B/ST2/03407.}
	
	\dataavailability{The hybrid EOS tables and posterior of Ref.~\cite{Ayriyan2026} are available on Zenodo (doi:10.5281/zenodo.17024839). The agnostic ensembles are publicly available at doi:10.5281/zenodo.10101447~\cite{KomoltsevZenodo} and doi:10.5281/zenodo.15390534~\cite{FinchZenodo}.}
	
	\acknowledgments{We thank David Blaschke for suggesting this comparison and for discussions. We are grateful to O.~Komoltsev, A.~Kurkela, T.~Gorda and to E.~Finch and collaborators for making their EOS ensembles publicly available. Generative AI (Claude, Anthropic) was used to assist in writing Python scripts for data analysis and figure generation, as well as in editing the manuscript. All results and the final text were reviewed and verified by the authors.}
	
	\conflictsofinterest{The authors declare no conflicts of interest.}
	
	\abbreviations{Abbreviations}{%
		The following abbreviations are used in this manuscript:\\
		
		\noindent
		\begin{tabular}{@{}ll}
			CFL & Color-flavor locked\\
			EOS & Equation of state\\
			GP & Gaussian process\\
			HPD & Highest posterior density\\
			MAP & Maximum a posteriori\\
			NICER & Neutron Star Interior Composition Explorer\\
			NJL & Nambu--Jona-Lasinio\\
			NS & Neutron star\\
			pQCD & Perturbative quantum chromodynamics\\
			qLMXB & Quiescent low-mass X-ray binary\\
			$\chi$EFT & Chiral effective field theory
		\end{tabular}
	}
	
	\begin{adjustwidth}{-\extralength}{0cm}
		
		\reftitle{References}

		\PublishersNote{}
	\end{adjustwidth}
\end{document}